\documentclass[aps,twocolumn]{revtex4}

\usepackage{graphics}
\usepackage{epsfig}
\usepackage{bm}
\usepackage{amsmath,amssymb}

\usepackage{graphics}
\usepackage{epsfig}

\usepackage{amsmath}
\usepackage{amssymb}
\usepackage{stmaryrd}

\def\ov#1{\overline{#1}}

\def\pd#1#2{\frac{\partial #1}{\partial #2}}

\def\cal#1{\mathcal{#1}}

\newcommand{\bc}{\begin{center}}
\newcommand{\ec}{\end{center}}
\newcommand{\bt}{\begin{tabbing}}
\newcommand{\et}{\end{tabbing}} 
\newcommand{\be}{\begin{eqnarray*}}
\newcommand{\ee}{\end{eqnarray*}}
\newcommand{\bs}{\begin{slide}}
\newcommand{\es}{\end{slide}}

\begin{document}

\title{Asymptotic Analysis of the FitzHugh-Nagumo Equations}

\author{Alain J.~Brizard and Desmond L. Carrico}
\affiliation{Department of Physics,  Saint Michael's College, Colchester, VT 05439, USA} 

\begin{abstract}
The asymptotic limit-cycle analysis of the FitzHugh-Nagumo (FHN) model is presented. The FHN equations $\dot{x} = F(x,y;{\bf a})$ and $\dot{y} = \epsilon\,G(x,y;{\bf a})$ are two nonlinearly coupled equations, which linearly depend on the control parameters ${\bf a}$, while the ordering parameter $\epsilon \ll 1$ is assumed to be small. In this work, we derive an explicit analytical expression for the relaxation-oscillation period $\epsilon^{-1}T({\bf a})$ that is accurate to within 1\% of their numerical values.
\end{abstract}

\date{\today}


\maketitle

\section{\label{sec:FHN}FitzHugh-Nagumo Model}

The FitzHugh-Nagumo (FHN) equations \cite{FitzHugh_1961,Nagumo_1962,FHN_Scholarpedia} provide a simple 2D model describing the activation and deactivation of spiking behavior in neurons. In the past few years, historical reviews \cite{Chialva_2023,Cebrian-Lacasa_2024} have laid out the significance of the FHM equations beyond its neurophysiological birthplace associated with the 4D model of Hodgkin and Huxley  \cite{Hodgkin_Huxley_1952}. 

The FHN equations are often described as a simple generalization of the van der Pol (vdP) equation $\ddot{x} - \nu\,(1 - x^{2})\,\dot{x} + x = a$ \cite{vdP_1926,Cartwright_1960,Diener_1984,Takashi_2007,Ginoux_Letellier_2012,Kovacic_2026}, which represent the paradigm for large-amplitude relaxation oscillations in the limit $\nu \gg 1$ for an arbitrary bias parameter $-1 < a < 1$. The period of the vdP relaxation oscillations for the unbiased case ($a = 0$) was calculated by Dorodnitsyn \cite{Dorodnitsyn_1953}, who used a sophisticated asymptotic analysis to obtain an expression $T_{\rm vdP}(0) = \nu\,(3 - \ln 4) + 3\,\alpha\,\nu^{-1/3} + {\cal O}(\nu^{-1})$ in the limit  $\nu \gg 1$, where $\alpha \simeq 2.3381$ is the lowest negative root of the Airy function \cite{NIST_Airy} ${\sf Ai}(-\alpha) = 0$. 

In recent work \cite{Brizard_Carrico}, we adopted an abridged asymptotic analysis to derive an expression for the period $T_{\rm vdP}(a)$ of relaxation oscillations, where corrections of order $\alpha\,\nu^{-1/3}$ were calcutated. The primary purpose of the present work is to use a similar abridged asymptotic analysis to calculate the FHN period by retaining the same lowest-order correction.

\subsection{Nagumo electronic circuit}

Nagumo \cite{Nagumo_1962} introduced an electric-circuit representation of the FitzHugh model \cite{FitzHugh_1961}, in which a three-segment parallel circuit is built from a capacitor $C$ in one segment, in parallel with a tunnel diode in series with an emf ${\cal E}_{D}$ in a second segment, and an $LR$-segment with a resistor $R$ connected in series with an inductor $L$.  

The Kirchhoff junction equation for the Nagumo circuit is expressed as the sum of three currents equal to the constant external current $I$ that flows into the three-segment junction:
\begin{equation}
I \;=\; I_{C} \;+\; I_{D}({\cal E}) \;+\; I_{R}, 
\label{eq:I_K}
\end{equation}
where $I_{C}$ is the capacitor current, $ I_{D}({\cal E})$ is the diode current (which depends on the potential difference ${\cal E}$ across the diode), and $I_{R}$ is the current flowing through the $LR$ segment. 

By denoting the potential difference across each segment as $V$, we obtain the capacitor current $I_{C} = C\,dV/dt$, and the LR current $I_{R}$ yields the relation 
\begin{equation}
V \;=\; R\,I_{R} \;+\; L\,dI_{R}/dt. 
\label{eq:I_V}
\end{equation}
Lastly, we define the potential difference ${\cal E} = V - {\cal E}_{D}$ across the tunnel diode, so that the tunnel-diode current is modeled \cite{Esaki_1976,Moulin_2019} as a generic cubic polynomial in the relative potential variable $({\cal E} - {\cal E}_{0})/\Delta{\cal E}$:
\begin{equation}
I_{D}({\cal E}) \;=\; I_{0} \;-\; \frac{\Delta{\cal E}}{R_{0}} \left[ \left(\frac{{\cal E} - {\cal E}_{0}}{\Delta{\cal E}}\right) \;-\;  \frac{1}{3}  \left(\frac{{\cal E} - {\cal E}_{0}}{\Delta{\cal E}}\right)^{3} \right],
\label{eq:I_D}
\end{equation}
where $I_{0}$ flows through the diode when the potential difference is ${\cal E}_{0}$, which defines the negative resistance 
\begin{equation}
1/I^{\prime}_{D}({\cal E}_{0}) \;\equiv\; -\,R_{0} \;<\; 0,
\label{eq:R0_def}
\end{equation}
which is the result of quantum tunneling effects \cite{Esaki_1976}. The potential differences ${\cal E}_{0} \pm \Delta{\cal E}$, on the other hand, are used to define the maximum and minimum $I_{D}({\cal E}_{0} \mp \Delta{\cal E}) = I_{0} \pm \frac{2}{3}\,\Delta{\cal E}/R_{0}$ of the tunnel-diode current \eqref{eq:I_D}.

\subsection{Dimensionless FHN equations}

By introducing the following dimensionless variables: the diode potential $x = ({\cal E} - {\cal E}_{0})/\Delta{\cal E}$ and the resistor current $y = (I_{0} + I_{R})R_{0}/\Delta{\cal E}$, the Kirchhoff junction equation \eqref{eq:I_K} becomes
\begin{equation}
c \;=\; \dot{x} \;+\; x^{3}/3 \;-\; x \;+\; y,
\label{eq:x_FHN}
\end{equation}
where  the negative-resistance parameter $c = IR_{0}/\Delta{\cal E} > 0$ is linearly proportional to the input current $I$, and we introduced the dimensionless time derivative $\dot{x} = R_{0}C\;dx/dt$, which is normalized to the $R_{0}C$ time constant. 

This equation is coupled to the resistor-current equation \eqref{eq:I_V}, now written in dimensionless form as
\begin{equation}
x \;=\; b\,y \;-\; a \;+\; \epsilon^{-1}\,\dot{y},
\label{eq:y_FHN}
\end{equation}
where the auxiliary parameters $a = (RI_{0} + {\cal E}_{D} + {\cal E}_{0})/\Delta{\cal E}$ and $b = R/R_{0} > 0$ are arbitrary constants, and the dimensionless parameter is $\epsilon = \omega^{2}(R_{0}C)^{2} \ll 1$ is assumed to be small, where $\omega = 1/\sqrt{LC}$ is the natural $LC$ frequency (i.e., the LC period is chosen to be much longer than the $R_{0}C$ time constant). 

Nagumo \cite{Nagumo_1962} then introduced the following constraints on the parameters $(a,b)$: 
\begin{equation}
0 \;<\; b \;<\; 1 \;\;{\rm and}\;\; 1 \;-\; \frac{2}{3}\,b \;<\; a \;<\; 1.
\label{eq:ab_Nagumo}
\end{equation}
in order to match the FitzHugh model \cite{FitzHugh_1961}. Nagumo also required that $\epsilon\,b < 1$, which is guaranteed by the asymptotic limit $\epsilon \ll 1$ adopted in the remainder of this work.

\subsection{Purpose of this work}

There is a large amount of literature on the FHN equations and its extensions \cite{FHN_Scholarpedia}. As a simplification of the four-variable Hodgkin-Huxley model \cite{Hodgkin_Huxley_1952}, the FHN model \cite{Nagumo_1962} combines: (i) the membrane potential $V$ and the sodium activation variable $m$ as the membrane potential variable $x$; (ii) the sodium inactivation variable $h$ and the potassium activation parameter $n$ as the recovery variable $y$; and (iii) the membrane current is represented by the stimulus current $c$. 

Like the Van der Pol paradigm \cite{Ginoux_Letellier_2012,Kovacic_2026}, these equations display a Hopf bifurcation at a critical value of the control parameter $c$, where a stable fixed point is replaced by a stable limit cycle. Once a stable limit cycle is created, a sudden transition from a small-amplitude oscillation to a large-amplitude relaxation oscillation is described as a canard explosion. Additional extensions of the FHN model, which include traveling-wave solutions \cite{Krupa_1997}, will not be explored in this work. 

The purpose of this work is to derive a general expression for the FHN period $T_{\alpha}(c;a,b,\epsilon) = T_{0}(c;a,b,\epsilon) + \alpha\,\delta T(c;a,b,\epsilon) + \cdots$ as a function of the control parameter $c$, for arbitrary auxiliary parameters $(a,b)$ subject to the Nagumo constraints \eqref{eq:ab_Nagumo}, in the asymptotic limit $\epsilon \ll 1$. By using an abridged asymptotic analysis derived from the Dorodnitsyn analysis, we will derive an expression for the lowest-order correction $\delta T(c;a,b,\epsilon)$, which will improve the accuracy of the FHN period $T_{\alpha}(c;a,b,\epsilon)$ from $4\,\%$, using $T_{0}(c;a,b,\epsilon)$ alone, to within $1\,\%$ when compared to numerical values of the FHN period obtained by direct numerical solution of the FHN equations.

\section{FitzHugh-Nagumo equations}

The FHN equations \cite{FHN_Scholarpedia} offer a simple 2D model used to study the conditions leading to firing of neuron cells. Here, the FHN equations are expressed as
\begin{eqnarray}
\dot{x} & = & x \;-\; x^{3}/3 \;+\; c \;-\; y, \label{eq:x_dot} \\
\dot{y} &=& \epsilon \left[ x \;+\; (\ov{c} - y)\;\cos^{2}\theta \right], \label{eq:y_dot}
\end{eqnarray}
where $c$ is a control parameter and $\epsilon \ll 1$ is assumed to be a small. In addition, in order to match the Nagumo constraints \eqref{eq:ab_Nagumo}, we will use the auxiliary parameters $0 < b = \cos^{2}\theta < 1$ and $a = \ov{c}\,\cos^{2}\theta$ in what follows, where the ratio $\ov{c} = a/b$ satisfies the constraints
\begin{equation}
\tan^{2}\theta \;+\; \frac{1}{3} \;<\; \ov{c} \;<\; \sec^{2}\theta.
\label{eq:ovc}
\end{equation}
Here, the lower bound introduces the constraint 
\begin{equation}
0 \;<\; \theta \;<\; \Theta(\ov{c}) \;\equiv\; \arctan\left(\sqrt{\ov{c} - 1/3}\right),
\label{eq:Theta_Nagumo}
\end{equation}
which immediately satisfies the upper bound since $\ov{c} < \sec^{2}\Theta(\ov{c}) = \ov{c} + 2/3$. For the remainder of this work, we will use $\epsilon = 10^{-3}$ and the numerical auxiliary parameters
\begin{equation}
\left. \begin{array}{rcl}
(a,b,\ov{c} \equiv a/b) &=& (3/5,4/5,3/4) \\
\theta_{0} \equiv \arccos(\sqrt{b}) &=& \arccos(2/\sqrt{5})
\end{array}\right\}
\label{eq:numerical}
\end{equation}
for all numerical calculations presented in this work. These numerical parameters were used in our previous (unpublished) work \cite{Brizard_2021} to derive an expression for $T_{0}(c;a,b,\epsilon)$.

\begin{figure}
\epsfysize=2in
\epsfbox{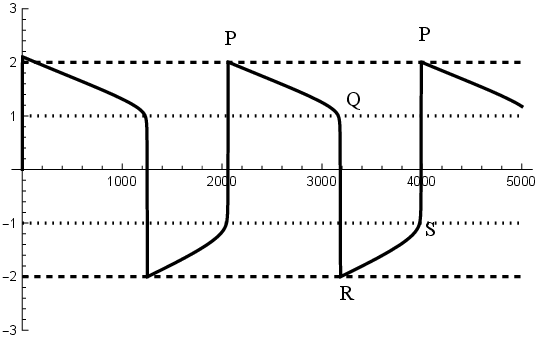}
\caption{FHN solution $x(t)$ for $c = 1$. The cycle PQRSP shows that the amplitude of oscillation is approximately $A \simeq 2$, while the period is approximately calculated from the slow segments P $\rightarrow$ Q and R $\rightarrow$ S.}
\label{fig:x_sol}
\end{figure}

\begin{figure}
\epsfysize=1.5in
\epsfbox{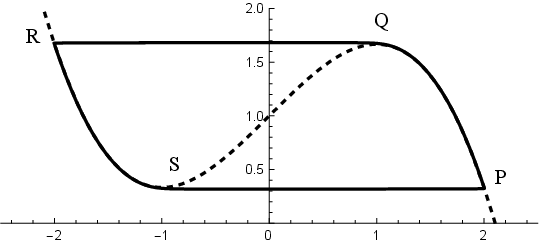}
\caption{Limit cycle PQRSP in the $(x,y)$-plane for $c = 1$, where the dashed curve is the $x$-nullcline $y(x) = x - x^3/3 + 1$.}
\label{fig:cycle}
\end{figure}

\subsection{Fixed-point analysis}

The FHN nullcline equations are
\begin{equation}
\left. \begin{array}{rl}
x-{\rm nullcline}: & f(x) = x \;-\; x^{3}/3 \;+\; c \\
 & \\
 y-{\rm nullcline}: & g(x) = \ov{c} \;+\; x\;\sec^{2}\theta
 \end{array} \right\},
 \label{eq:nullcline}
 \end{equation}
which intersect at a single fixed point $(x_{0}, y_{0})$, where $x_{0}(c)$ is the single real root of the cubic equation
 \begin{equation}
 4\,x^{3} \;+\; 12\,\tan^{2}\theta\;x \;-\; 12\,(c - \ov{c}) \;=\; 0.
 \label{eq:FHN_cubic}
 \end{equation}
The three roots of this equation are
\begin{eqnarray}
x_{1} &=& \tan\theta \left[i\;\sqrt{3}\,\cosh\left(\frac{\psi}{3}\right) - \sinh\left(\frac{\psi}{3}\right)\right] \nonumber \\
 &=& i\;\sqrt{3\,\left(\tan^{2}\theta + x_{c}^{2}/4\right)} - \frac{1}{2}\,x_{c} \equiv z_{c}(\theta,\ov{c}), \label{eq:x1_c} \\
x_{2} & = & 2\,\tan\theta\,\sinh\left(\frac{\psi}{3}\right) \;\equiv\; x_{c}(\theta,\ov{c}),  \label{eq:x2_c}\\
x_{3}  &=& -\tan\theta \left[i\;\sqrt{3}\,\cosh\left(\frac{\psi}{3}\right) + \sinh\left(\frac{\psi}{3}\right)\right]  \nonumber \\
 &=& -\;i\;\sqrt{3\,\left(\tan^{2}\theta + x_{c}^{2}/4\right)} - \frac{1}{2}\,x_{c} \equiv z_{c}^{*}(\theta,\ov{c}), \label{eq:x3_c}
\end{eqnarray}
where the imaginary phase is
\begin{equation}
    \psi(c;\theta,\ov{c}) \;=\; {\rm arcsinh}\left[\frac{3}{2}\,\cot^{3}\theta\,(c - \ov{c})\right].
\label{eq:psi_xc}
\end{equation}
Since only one root is real, the $y$-coordinate of the fixed point is $y_{c} = \ov{c} + x\;\sec^{2}\theta$.

\begin{figure}
\epsfysize=2.in
\epsfbox{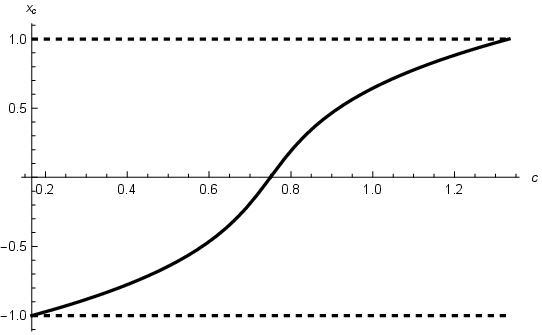}
\caption{Plot of the real root $x_{c}(c) = \sinh\left[\sinh^{-1}(12\,c - 9)/3\right]$ versus $1/6 \leq c \leq 4/3$, where $x_{c}(1/6) = -1$ and $x_{c}(4/3) = 1$.}
\label{fig:xc_plot}
\end{figure}

Figure \ref{fig:xc_plot} shows a plot of the real root \eqref{eq:x2_c}, using the numerical auxiliary parameters \eqref{eq:numerical}, which clearly displays an odd parity about $c = 3/4$. We note that, for general auxiliary parameters, the critical range $-1 \leq x_{c} \leq +1$ corresponds to 
\begin{equation}
\ov{c}_{-} \equiv \ov{c} - \tan^{2}\theta - \frac{1}{3} \;\leq\; c \;\leq\; \ov{c} + \tan^{2}\theta + \frac{1}{3} \equiv \ov{c}_{+}.
\label{eq:c_range}
\end{equation}
We also note that, since we require the negative-resistance parameter $c > 0$ to be positive, we must have $\ov{c}_{-} > 0$, which is guaranteed by Eq.~\eqref{eq:ovc}.

\subsection{Linear Stability of the Fixed Point $(x_{c},y_{c})$}

We now explore the linear stability of the fixed point $(x_{c},y_{c} = \ov{c} + x\sec^{2}\theta)$, which is determined from the Jacobian matrix
\begin{equation}
{\sf J}_{0}(c) \;=\; \left( \begin{array}{cc} 
1 \;-\; x_{c}^{2} & -\,1 \\
\epsilon & -\,\epsilon\,\cos^{2}\theta
\end{array} \right),
\end{equation}
where the trace is 
\begin{equation}
\tau(c) \;=\; (1 - \epsilon\,\cos^{2}\theta) - x_{c}^{2}
\label{eq:trace}
\end{equation}
and the determinant is 
\begin{equation}
\Delta(c) \;=\; \epsilon\,\cos^{2}\theta\;\left(x_{c}^{2} + \tan^{2}\theta\right) \;\equiv\; D_{c} \;>\; 0. 
\label{eq:Delta_xc}
\end{equation}
The normal mode analysis $(\delta\ov{x},\delta\ov{y})\,\exp(\lambda\,t)$ is based on the eigenvalue equation $\lambda^{2} - \,\tau\,\lambda + \Delta = 0$, which yields the solutions $\lambda_{\pm} = \tau/2 \pm \sqrt{\tau^{2}/4 - \Delta}$, where the radicand is
\begin{eqnarray}
\tau^{2}(c)/4 - \Delta(c) &=& \frac{1}{4}\,(1 - x_{c}^{2}) \left(1 - x_{c}^{2} - \epsilon\,\cos^{2}\theta\right) \label{eq:radicand} \\
 &&-\; \frac{\epsilon}{4}\,\cos^{2}\theta \left(1 + 4\,\tan^{2}\theta - \epsilon\,\cos^{2}\theta\right).
\nonumber
\end{eqnarray}
Since $\Delta > 0$, the linear stability landscape is divided into four sectors, where the fixed point is either: a stable node (SN) if $\tau < 0$ and $\tau^{2} > 4\Delta$; a stable focus (SF) if $\tau < 0$ and $\tau^{2} < 4\,\Delta$; an unstable focus (UF)  if $\tau > 0$ and $\tau^{2} < 4\,\Delta$; or an unstable node (UN)  if $\tau > 0$ and $\tau^{2} > 4\,\Delta$.

\begin{figure}
\epsfysize=2.in
\epsfbox{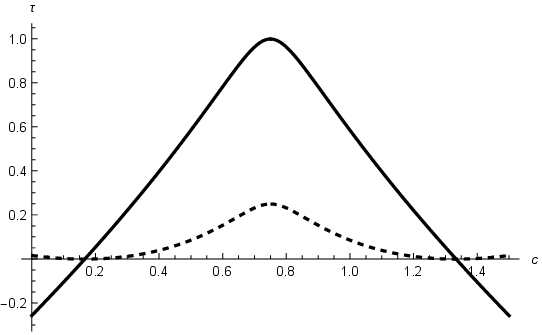}
\caption{Plots of the trace (solid curve) $\tau(c) = (1 - 4\epsilon/5) - x_{c}^{2}(c)$, and the radicand (dashed curve) $\tau^{2}(c)/4 - (4\epsilon/5)\,[x_{c}^{2}(c) + 1/4]$, in the control parameter range $1/6  <  c <  4/3$ where the trace $\tau(c)$ is positive, using the numerical auxiliary parameters \eqref{eq:numerical}.}
\label{fig:Marginal}
\end{figure}

\begin{figure}
\epsfysize=4.2in
\epsfbox{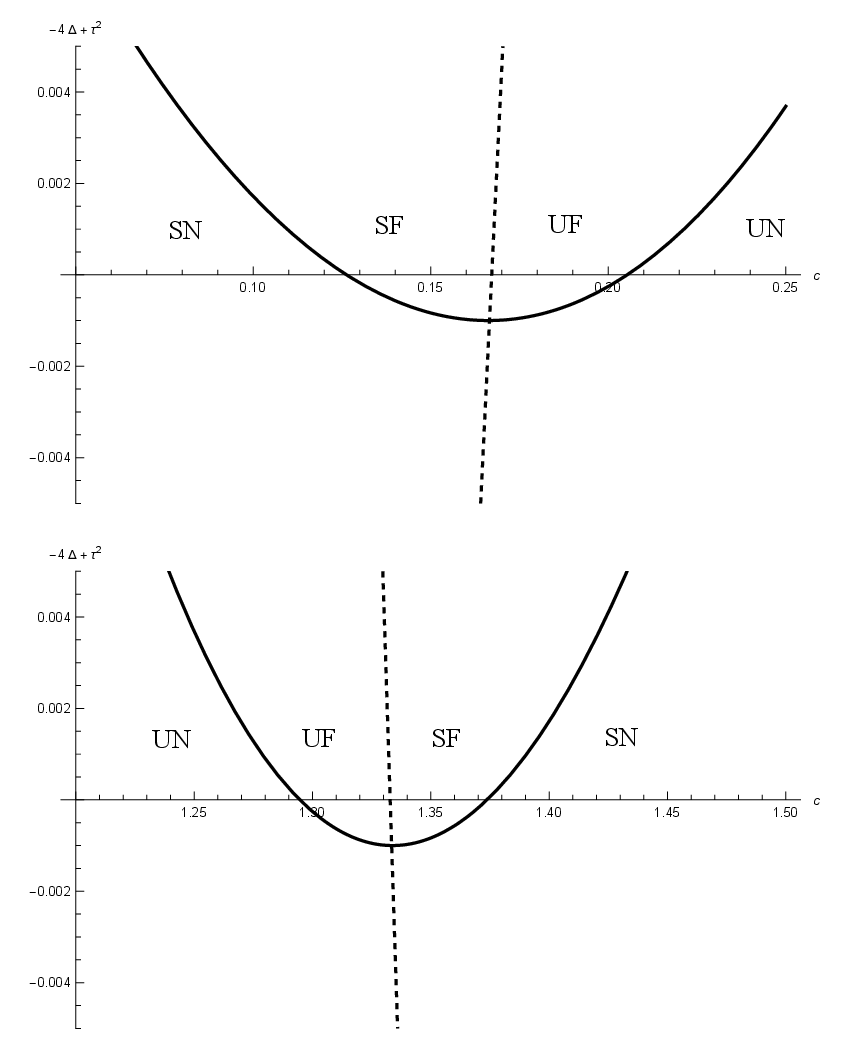}
\caption{Plots of the trace (dashed curve) $\tau(c)$, and the radicand (solid curve) $\tau^{2}(c)/4 - \Delta(c)$, in the vicinity of (top) the lower marginal-stability point $c_{-}(\epsilon)$ or (bottom) the upper marginal-stability point $c_{+}(\epsilon)$, using the numerical auxiliary parameters \eqref{eq:numerical}. Here, the fixed point $(x_{c},y_{c})$ is either stable as a node (SN) or a focus (SF), or unstable as a node (UN) or a focus (UF).}
\label{fig:Marginal_2}
\end{figure}

Marginal stability $(\tau = 0)$ occurs when $x_{c0}(\epsilon) = \pm\sqrt{1 - \epsilon\,\cos^{2}\theta}$, which yields the solutions for the minimum and maximum control parameters 
\begin{eqnarray}
    \left( \begin{array}{c}
    c_{+}(\epsilon) \\
    c_{-}(\epsilon)
    \end{array} \right) &=& \ov{c} \pm \frac{1}{3}\,(1 + 3\,\tan^{2}\theta - \epsilon\,\cos^{2})\sqrt{1 - \epsilon\,\cos^{2}\theta} \nonumber \\
 &=& \left( \begin{array}{c}
    \ov{c}_{+} \;-\; \epsilon/2 \;+\; \cdots \;<\; \ov{c}_{+} \\
    \ov{c}_{-} \;+\; \epsilon/2 \;+\; \cdots \;>\; \ov{c}_{-}
    \end{array} \right).
\end{eqnarray}
Hence, the fixed point is stable if $c < c^{-}(\epsilon)$ or $c > c^{+}(\epsilon)$, while, in the limit $\epsilon \ll 1$, a stable limit cycle exists when
\begin{equation}
\ov{c}_{-} \;<\; c_{-}(\epsilon) \;<\; c \;<\; c_{+}(\epsilon) \;<\; \ov{c}_{+}.
   \label{eq:marginal}
\end{equation}
It is clear that the special case $c = 3/4$ (the mid-point between $1/6$ and $4/3$) corresponds to the most unstable fixed point, i.e., the limit cycle with the shortest period. Figure \ref{fig:Marginal} shows a plot of the trace \eqref{eq:trace}, shown as a solid curve, using the numerical auxiliary parameters \eqref{eq:numerical}, which is positive in the range \eqref{eq:marginal}. In addition, the radicand \eqref{eq:radicand} is shown as a dashed curve. The linear stability landscape is highlighted in Fig.~\ref{fig:Marginal_2} in the vicinity of (top) the lower marginal-stability point $c_{-}(\epsilon)$ or (bottom) the upper marginal-stability point $c_{+}(\epsilon)$, which shows the trace (dashed curve) $\tau(c)$ and the radicand (solid curve) $\tau^{2}(c)/4 - \Delta(c)$, using the numerical auxiliary parameters \eqref{eq:numerical}. 

\begin{figure}
\epsfysize=2.8in
\epsfbox{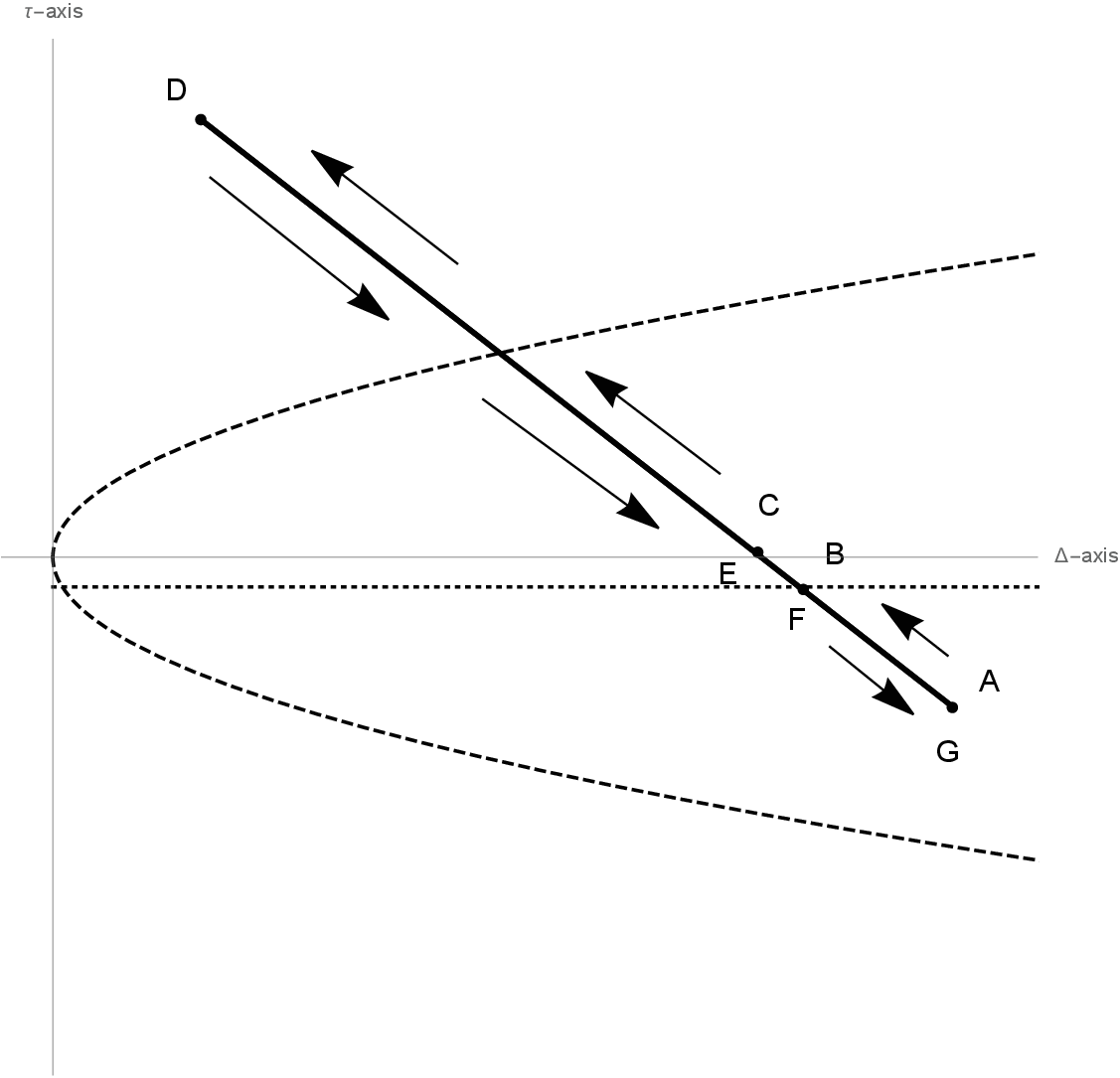}
\caption{Path in the stability (trace-versus-determinant) space for $0 \leq c \leq 3/2$. The dashed parabola denotes $\Delta(c) = \tau^{2}(c)/4$ and the horizontal dotted line at $\tau(c) = -\,4\epsilon/5$ represents the location where $x_{c} = \pm1$. The description of the path ABCDEFG is presented in the text.}
\label{fig:FHN_path}
\end{figure}

Figure \ref{fig:FHN_path} shows a path in the stability (trace-versus-determinant) space for $0 \leq c \leq 3/2$ for $\epsilon = 10^{-3}$ with the numerical auxiliary parameters \eqref{eq:numerical}. The path begins at $c = 0$ (A), where the fixed point is stable (SN). As $c$ increases, it first reaches $c = 1/6$ (B) where the fixed point is at the critical point $x_{0} = -1$ of the $x$-nullcline. At $c = c_{-}(\epsilon) = 0.167167$ (C), the fixed point becomes marginally stable $(\tau = 0)$. A Hopf bifurcation yields a stable limit cycle for $c > c_{-}(\epsilon)$ as we go through $c_{0}$ (D) until we return to marginal stability at $c = c_{+}(\epsilon) = 1.33283$ (E). As $c$ continues to increase, we reach $c = 4/3$ (F), when the fixed point is at the critical point $x_{0} = +1$ of the $x$-nullcline, and then ultimately we return to the starting point of the path at $c = 3/2$ (G). We note that at point D ($c = 3/4$), the trace $\tau$ reaches its highest (positive) value, which corresponds to the fastest firing rate.

\section{\label{sec:Canard}Canard Transitions for the \\ FHN Equations}

While the marginal stability condition \eqref{eq:marginal} tells us when relaxation oscillations can occur, it turns out that large-amplitude oscillations can occur sooner, based on the following singular canard-transition perturbation analysis \cite{Diener_1984,Fenichel_1979,Krupa_1997,Ginoux_2011}.

The singular canard perturbation equation for the FHN equations \eqref{eq:x_dot}-\eqref{eq:y_dot}   is
\begin{equation}
\epsilon\left[x + \cos^{2}\theta \left(\ov{c} - \Phi\right)\right] = \pd{\Phi}{x} \left( x - \frac{x^{3}}{3} + c - \Phi\right),
\end{equation}
where $\Phi_{c}(x,\epsilon) = \sum_{k=0}\epsilon^{k}\Phi_{k}(x)$ and $c(\epsilon) = \sum_{k=0}\epsilon^{k}c_{k}$.  At lowest order $(\epsilon = 0)$, we find $\Phi_{0}(x) = x - x^{3}/3 + c_{0}$, which has two critical points at $x_{c} = \pm 1$. 

At first order, we find
\begin{equation}
\cos^{2}\theta\left[x\,\sec^{2}\theta + \ov{c} - \Phi_{0}(x)\right] = \Phi_{0}^{\prime}(x)\left[ c_{1}  - \Phi_{1}(x)\right],
\end{equation}
where the right side vanishes at the critical points $x = \pm 1$ of $\Phi^{\prime}_{0}(x) \equiv -\,(x\mp 1)\,\Psi_{0}^{\pm}(x)$. In order for $\Phi_{1}(x)$ to be regular at the critical points, we require the left side to also vanish at $x = \pm 1$. Hence, we find 
\[ \pm\,\sec^{2}\theta \;+\; \ov{c} \;-\; \left(c_{0}^{\pm} \;\pm\; \frac{2}{3}\right) \;=\; 0, \]
which yields 
\begin{equation}
c_{0}^{\pm} \;=\; \ov{c} \;\pm\; \sec^{2}\theta \;\mp\; \frac{2}{3} \;=\; \ov{c} \;\pm\; \left( \tan^{2}\theta \;+\; \frac{1}{3}\right) \;\equiv\; \ov{c}_{\pm}. 
\end{equation}
By factoring both sides by $x \mp 1$, we find 
\[ H_{1}^{\pm}(x) \;=\; -\,\Psi_{0}^{\pm}(x)\,\left( c_{1} \;-\frac{}{} \Phi_{1}(x)\right), \]
where 
\[ H_{1}^{\pm}(x) = \frac{1}{3}\,\cos^{2}\theta \left( x^{2} \pm x + 1 + 3\,\tan^{2}\theta\right) \] 
and $\Psi_{0}^{\pm}(x) = (x \pm 1)$. Hence, the first-order solution is 
\begin{equation}
\Phi_{1}(x) \;=\; c_{1} \;+\; K_{1}(x), 
\label{eq:canard_1}
\end{equation}
where 
\[ K_{1}(x) \;=\; \frac{\cos^{2}\theta}{3\,(x \pm 1)} \left( x^{2} \pm x + 1 + 3\,\tan^{2}\theta\right). \]

At the second order, we find
\[ -\,\cos^{2}\theta\,\Phi_{1} \;=\; \Phi_{0}^{\prime}\,(c_{2} - \Phi_{2}) \;+\; \Phi_{1}^{\prime}\,(c_{1} - \Phi_{1}), \]
which can be expressed as
\begin{equation}
R_{2}(x) \;-\; \cos^{2}\theta\,c_{1} \;=\; \Phi_{0}^{\prime}(x)\left( c_{2} \;-\frac{}{} \Phi_{2}(x)\right),
\end{equation}
where $R_{2}(x) = K_{1}(x)\,[K_{1}^{\prime}(x) - \cos^{2}\theta]$. Once again, since the right side vanishes at the critical point $x = \pm 1$ of $\Phi_{0}(x)$, we require that 
\begin{equation}
c_{1}^{\pm} \;=\; \sec^{2}\theta\;R_{2}(\pm 1) \;=\; \mp \frac{1}{8} \left( \sec^{2}\theta \;+\; 2 \right).
\end{equation}

\begin{figure}
\epsfysize=3in
\epsfbox{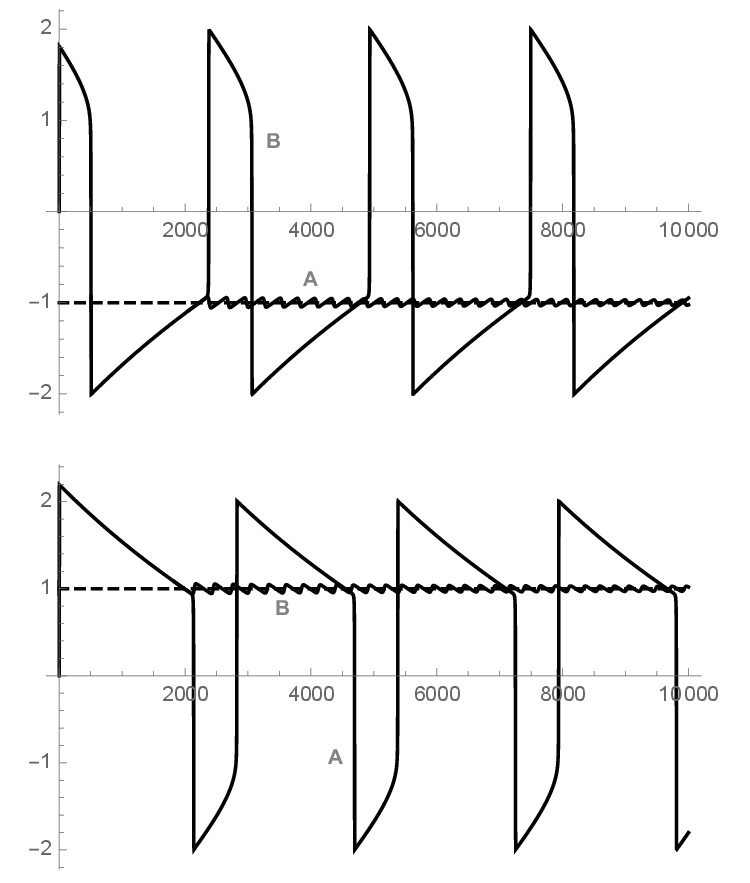}
\caption{Canard behavior in the FHN equations for $\epsilon = 10^{-3}$ with the numerical auxiliary parameters \eqref{eq:numerical}. (top) Canard explosion $c = 0.16707\,(A) \rightarrow 0.16708\,(B)$, compared with the predicted canard transition parameter $c^{-}(\epsilon) = 1/6 +13\,\epsilon/32 = 0.167073$ (bottom) Canard implosion $c = 1.33292\,(A) \rightarrow 1.33293\,(B)$, compared with the predicted canard transition parameter $c^{+}(\epsilon) = 4/3 - 13\,\epsilon/32 = 1.332927$.}
\label{fig:FHN_canard}
\end{figure}

Hence, when truncated at first order in $\epsilon$, the canard explosion and implosion occur at 
\begin{equation}
\left. \begin{array}{rcl}
c^{-}(\epsilon) &=& \ov{c}_{-} \;+\; \epsilon\,(\sec^{2}\theta + 2)/8 \;>\; \ov{c}_{-} \\
c^{+}(\epsilon) &=& \ov{c}_{+} \;-\; \epsilon\,(\sec^{2}\theta + 2)/8 \;<\; \ov{c}_{+} 
\end{array} \right\},
\end{equation}
respectively. These values agree very well with the numerical results shown in Fig.~\ref{fig:FHN_canard}, where we used the numerical auxiliary parameters \eqref{eq:numerical} with $\epsilon = 10^{-3}$. We note that the canard explosion occurs between points B ($c = 1/6$) and C ($c = c_{-}$) in Fig.~\ref{fig:FHN_path}, while the canard implosion occurs between points E ($c = c_{+}$) and F ($c = 4/3$), i.e., these canard events occur between marginal stability and the fixed point located at the critical points $\pm 1$ of the $x$-nullcline.

\section{\label{sec:cycle}Limit Cycle PQRSP}

Figures \ref{fig:x_sol}-\ref{fig:cycle} show that the solution $x(t)$ exhibits a relaxation oscillation that moves along the limit cycle PQRSP in the $(x,y)$-plane. In Fig~\ref{fig:cycle}, we see that the solution on segments PQ and RS move along the $x$-nullcline: $y(x) = x - x^3/3 + c$. Here, the points Q and S are located at the critical points $(x,y)_{\rm Q} = (1,2/3+c)$ and $(x,y)_{\rm S} = (-1,-2/3 + c)$. The points P and R, on the other hand, are located at $(x,y)_{\rm P} = (X_{\rm P},Y_{\rm P})$ and $(x,y)_{\rm R} = (X_{\rm R},Y_{\rm R})$, where $(X_{\rm P},X_{R}) = \pm\,2 \pm \delta x^{\pm}$ and $(Y_{\rm P},Y_{\rm R}) = c \mp\,(2/3 + \delta y^{\pm})$. Since $(X_{\rm P},Y_{\rm P})$ and $(X_{\rm R},Y_{\rm R})$ are on the $x$-nullcline, we find $\delta y^{\pm} \simeq 3\,\delta x^{\pm}$.

The asymptotic analysis of the FHN limit cycle  PQRSP is broken down into two half-cycles PQR and RSP. The half-cycles PQR and RSP are, respectively, further broken down into the following segments 
\begin{eqnarray}
{\rm P} &\rightarrow& {\rm Q}^{-} \;\rightarrow\; {\rm Q}^{+} \;\rightarrow\; -\,1 \;\rightarrow\; {\rm R}, \label{eq:PQR} \\
{\rm R} &\rightarrow& {\rm S}^{-} \;\rightarrow\; {\rm S}^{+} \;\rightarrow\; +\,1 \;\rightarrow\;  {\rm P}. \label{eq:RSP}
\end{eqnarray}
Here, the notation $\pm$ refers to either before reaching a point in the near past $(-)$, or after leaving it in the near future $(+)$. As can be seen from Fig.~\ref{fig:x_sol}, the period of the cycle PQRSP is largely due to the segments ${\rm P} \rightarrow {\rm Q}^{-}$ and ${\rm R} \rightarrow {\rm S}^{-}$, while the remaining segments  have asymptotically small contributions in the limit $\epsilon \ll 1$. 

\section{\label{sec:PQR}Half-cycle PQR}

In this Section, we follow an abridged asymptotic analysis based on the pioneering work of Dorodnitsyn \cite{Dorodnitsyn_1953}, which was recently applied to the biased van der Pol equation \cite{Brizard_Carrico}.

\subsection{Segment P $\rightarrow$ Q$^{-}$}

We begin with the segment P $\rightarrow$ Q$^{-}$, which is located on the $x$-nullcline \eqref{eq:nullcline}. Hence, we find
\begin{eqnarray} 
\dot{y} &=& (1 - x^{2})\;\dot{x} \nonumber \\
 &=&  \epsilon\,\cos^{2}\theta\;\left[ x\,\sec^{2}\theta + \ov{c} - \left(x - \frac{x^{3}}{3} + c\right)\right] \nonumber \\
 &=& \frac{\epsilon}{3}\,\cos^{2}\theta \left[ x^{3} \;-\; x_{c}^{3} \;+\; 3\,\tan^{2}\theta\,(x - x_{c}) \right] \nonumber \\
  &=& \frac{\epsilon}{3}\,\cos^{2}\theta\;(x - x_{c})\,(x - z_{c})\,(x - z_{c}^{*}),
 \end{eqnarray}
which yields the derivative formula
\begin{eqnarray}
    \frac{\epsilon}{3}\,\cos^{2}\theta \,dt  &=& \frac{(1 - x^{2})\;dx}{(x - x_{1})(x - x_{2})(x - x_{3})} \nonumber \\
    &\equiv& \sum_{k=1}^{3}\,p_{k}\;d\ln(x - x_{k}), \label{eq:x_123}
\end{eqnarray}
where the cubic roots $(x_{1},x_{2},x_{3}) \equiv (x_{c},z_{c},z_{c}^{*})$ are defined in Eqs.~\eqref{eq:x1_c}-\eqref{eq:x3_c}, and the coefficients are defined as
\begin{equation}
\left. \begin{array}{rcl}
p_{1} &\equiv& -\,(1 - x_{1}^{2})/[(x_{1} - x_{2})(x_{3} - x_{1})] \\
p_{2} &\equiv& -\,(1 - x_{2}^{2})/[(x_{1} - x_{2})(x_{2} - x_{3})] \\
p_{3} &\equiv& -\,(1 - x_{3}^{2})/[(x_{2} - x_{3})(x_{3} - x_{1})]
\end{array}\right\}.
\label{eq:p_123}
\end{equation}
When the roots \eqref{eq:x1_c}-\eqref{eq:x3_c} are substituted into Eqs.~\eqref{eq:x_123}-\eqref{eq:p_123}, we obtain
 \begin{eqnarray}
D_{c} \,dt  &\equiv& A_{c}\,d\left[\ln(x - x_{c})\right] \;-\; B_{c}\,d\left[\ln Z_{c}(x)\right] \nonumber \\
   &&-\; C_{c}\,d\Phi_{c}(x;x_{0}),
    \label{eq:xcline_derivative}
\end{eqnarray}
where $D_{c}$ is the determinant defined in Eq.~\eqref{eq:Delta_xc}, and the coefficients $(A_{c},B_{c},C_{c})$ are defined as
\begin{equation}
\left. \begin{array}{rcl}
A_{c} &\equiv& 1 - x_{c}^{2} \\
B_{c} &\equiv& x_{c}^{2} \;+\; (1 + 3\,\tan^{2}\theta)/2 \\
C_{c} &\equiv& (3/2)\,x_{c}\sec^{2}\theta/{\rm Im}(z_{c})
\end{array} \right\},
\label{eq:ABC_c}
\end{equation}
where ${\rm Im}(z_{c}) = \sqrt{3\,(\tan^{2}\theta + x_{c}^{2}/4)}$. In addition, we introduced the definition
\begin{equation}
(x - z_{c})\,(x - z_{c}^{*}) = x^{2} + x\,x_{c} + x_{c}^{2} + 3\,\tan^{2}\theta \equiv Z_{c}(x),
\label{eq:Zc_x}
\end{equation}
and, using the identity
\[ \frac{i}{2}\,\ln\left(\frac{x - z_{c}^{*}}{x - z_{c}}\right) \equiv \arctan\left[\frac{(x + x_{c}/2)}{{\rm Im}(z_{c})}\right], \]
we introduced the function
\begin{eqnarray}
\Phi_{c}(x;x_{0}) &\equiv& \arctan\left[(x + x_{c}/2)/{\rm Im}(z_{c})\right] \nonumber \\
 &&-\; \arctan\left[(x_{0} + x_{c}/2)/{\rm Im}(z_{c})\right],
\label{eq:Phi_def}
\end{eqnarray}
which is defined in terms of  an arbitrary constant $x_{0}$.

Starting at point P $(x = X_{\rm P})$ on the half cycle PQR, we can now easily integrate Eq.~\eqref{eq:xcline_derivative} to obtain the expression for the time $t(x)$ from the initial point $X_{\rm P}$ up to an arbitrary point $x$ in the segment P $\rightarrow$ Q$^{-}$:
\begin{eqnarray}
D_{c}\,t(x) &=& A_{c}\,\ln\left(\frac{x - x_{c}}{X_{\rm P} - x_{c}}\right) \;-\;  B_{c}\,\ln\left(\frac{Z_{c}(x)}{Z_{c}(X_{\rm P})}\right) \nonumber \\
       &&-\; C_{c}\;\Phi_{c}(x;X_{\rm P}),
     \label{eq:tPQ_x}
\end{eqnarray}
which cannot be inverted to obtain $x(t)$. As we approach $x = 1^{+}$ (Q$^{-}$), we find the time taken to go from P to Q$^{-}$to be $t_{\rm Q}^{-} \equiv t(1^{+})$, where
\begin{eqnarray}
D_{c}\,t_{\rm Q}^{-} &=& A_{c}\,\ln\left(\frac{1 - x_{c}}{X_{\rm P} - x_{c}}\right) \;-\; B_{c}\,\ln\left(\frac{Z_{c}(1)}{Z_{c}(X_{\rm P})}\right) \nonumber \\
     &&-\; C_{c}\;\Phi_{c}(1;X_{\rm P}),
     \label{eq:tQ}
\end{eqnarray}
which will be evaluated explicitly once we obtain an expression for $X_{\rm P}$.

We now explore how the solution \eqref{eq:tPQ_x} behaves as we approach $1^{+}$. For this purpose, we use Eq.~\eqref{eq:tQ} to obtain
\begin{eqnarray}
D_{c}\,\left(t(x) - t_{\rm Q}^{-}\right) &=& A_{c}\,\ln\left(\frac{x - x_{c}}{1 - x_{c}}\right) \;-\; B_{c}\,\ln\left(\frac{Z_{c}(x)}{Z_{c}(1)}\right) \nonumber \\
    &&-\;  C_{c}\;\Phi_{c}(x;1).
    \label{eq:t-tQ}
\end{eqnarray}
Next, by substituting $x = 1 + \xi$ (with $\xi \ll 1$) into Eq.~\eqref{eq:t-tQ}, and expanding up to second order in $\xi$, we find
\begin{equation}
D_{c}\,\left[t(1 + \xi) - t(1)\right] \simeq -\;\frac{(x_{c}^{2} + \tan^{2}\theta)\,\xi^{2}}{(\ov{c}_{+} - c)}, 
\end{equation}
where $\ov{c}_{+}$ is defined in Eq.~\eqref{eq:c_range} and we substituted Eq.~\eqref{eq:Delta_xc}, which yields
\begin{equation}
\xi^{2}(t) \simeq \epsilon\,\cos^{2}\theta\,(\ov{c}_{+} - c)\left(t_{\rm Q}^{-} - t\right) \equiv \varepsilon_{\rm Q}\,\left(t_{\rm Q}^{-} - t\right).
\label{eq:varepsilon_Q}
\end{equation}
Hence, as we approach $1^{+}$, the {\it outside} solution $x(t)$ is approximated as
\begin{equation}
    x(t) \;\simeq\; 1 \;+\; \sqrt{\varepsilon_{\rm Q}\;\left(t_{\rm Q}^{-} - t\right)}.
    \label{eq:x_out}
\end{equation}
Here, we note that since $c < \ov{c}_{+}$, the square-root radicand is positive for $t < t_{\rm Q}^{-}$.

\subsection{\label{sec:Q_mp}Segment Q$^{-}$ $\rightarrow$ Q$^{+}$}

In the next segment, we explore the behavior of the FHN solution in the vicinity of point Q $(x = 1,\; Y_{\rm Q} = c + 2/3)$. This situation is described as a boundary-layer problem, whose solution is investigated through the transformation
\begin{eqnarray}
    x &=& 1 \;-\; \beta_{\rm Q}\;u, \label{eq:x_u} \\
    y &=& Y_{\rm Q} \;+\; \beta_{\rm Q}^{2}\,v, \label{eq:y_v} \\
    t &=& t_{\rm Q}^{-} \;+\; \beta_{\rm Q}^{2}\,(s + s_{0}), \label{eq:t_s}
\end{eqnarray}
where $s_{0}$ is a constant of integration and $\beta_{\rm Q}$ will be determined as follows.

By substituting this transformation into Eqs.~\eqref{eq:x_dot}-\eqref{eq:y_dot}, we obtain the approximate equations
\begin{eqnarray}
    \frac{du}{ds} &\simeq& \beta_{\rm Q}^{3}\,\left( u^{2} \;+\; v \right), \label{eq:u_s} \\
    \frac{dv}{ds} &\simeq&  \varepsilon_{\rm Q}(c),
    \label{eq:varepsilon_Q}
\end{eqnarray}
where $\varepsilon_{\rm Q}(c)$ is defined in Eq.~\eqref{eq:varepsilon_Q}. We now define $\sigma \equiv \varepsilon_{\rm Q}\,(s_{1} - s)$, so that $v = -\,\sigma$, and we use the Riccati transformation $u(s) \equiv \psi^{\prime}(\sigma)/\psi(\sigma)$, to obtain
\begin{eqnarray}
    \frac{du}{ds} &=& -\;\varepsilon_{\rm Q} \left[ \frac{\psi^{\prime\prime}}{\psi} \;-\;
    \left(\frac{\psi^{\prime}}{\psi}\right)^{2} \right] \nonumber \\
     &=& -\,\varepsilon_{\rm Q}\;\frac{\psi^{\prime\prime}}{\psi} \;+\; \varepsilon_{\rm Q}\;u^{2} \;=\; \beta_{\rm Q}^{3}\,u^{2} \;-\; \beta_{\rm Q}^{3}\;\sigma,
    \label{eq:u_sigma}
\end{eqnarray}
which yields the identity
\begin{equation}
    \beta_{\rm Q} \;\equiv\; \varepsilon_{\rm Q}^{1/3} \;=\; \left[ \epsilon\,\cos^{2}\theta\,\left(\ov{c}_{+} \;-\; c\right)\right]^{1/3},
\end{equation}
so that Eq.~\eqref{eq:u_sigma} yields the Airy equation \cite{NIST_Airy} $\psi^{\prime\prime} = \sigma\;\psi$, whose regular solution is $\psi(\sigma) = {\sf Ai}(\sigma)$. 

The solution \eqref{eq:x_u} is, therefore, expressed as
\begin{equation}
    x \;=\; 1 \;-\; \beta_{\rm Q}\;\frac{{\sf Ai}^{\prime}(\sigma)}{{\sf Ai}(\sigma)},
    \label{eq:x_Ai_Q}
\end{equation}
which yields, using ${\sf Ai}^{\prime}(\sigma)/{\sf Ai}(\sigma) \simeq -\,\sqrt{\sigma}$ in the limit $0 < \sigma \ll 1$ \cite{NIST_Airy}, the approximate {\it inside} solution
\begin{equation}
    x \;\simeq\; 1 \;+\; \beta_{\rm Q}\;\sqrt{\sigma} \;=\; 1 \;+\; \sqrt{\varepsilon_{\rm Q}\,\beta_{\rm Q}^{2}(s_{1} - s)}.
\end{equation}
This inside solution can be matched to the outside solution \eqref{eq:x_out}, now expressed as
\[
    x \;=\; 1 \;+\; \sqrt{\varepsilon_{\rm Q}\;(t_{\rm Q}^{-} - t)} \;=\; 1 \;+\; \sqrt{\varepsilon_{\rm Q}\;\beta_{\rm Q}^{2}(-s_{0} - s)},
\]
which yields the matching condition $s_{1} = -\,s_{0}$.

Finally, when the variable $x$ is near $1$, the variable $y$ is near $Y_{\rm Q}$, so that Eq.~\eqref{eq:y_v} becomes
\begin{equation}
    y \;=\; Y_{\rm Q} \;+\; \varepsilon_{\rm Q}^{5/3}\;(s + s_{0}) \;=\; c \;+\; 2/3 \;+\; \varepsilon_{\rm Q}^{5/3}\;(s + s_{0}), 
\end{equation}
which can be used to approximate $Y_{\rm R}$ as
\begin{equation}
    Y_{\rm R} \;=\; Y_{\rm Q} \;+\; \delta y^{-} \;\simeq\; c \;+\; 2/3 \;+\; \varepsilon_{\rm Q}^{5/3}\;s_{0},
\end{equation}
so that
\begin{equation}
    \delta y^{-} \;\equiv\; \varepsilon_{\rm Q}^{5/3}\;s_{0} \;\simeq\; 3\;\delta x^{-},
\end{equation}
and, therefore, the position $X_{\rm R}$ is approximately given as
\begin{equation}
    X_{\rm R} \;\equiv\; -2 \;-\; \delta x^{-} \;=\; -2 \;-\; \varepsilon_{\rm Q}^{5/3}\;s_{0}/3.
    \label{eq:XR_s0}
\end{equation}
Once we obtain an expression for $s_{0}$, this expression will be used later when we evaluate the transition time from R to S$^{-}$.

\subsection{Segment Q$^{+}$ $\rightarrow$ R}

The next segment will be broken into two regions representing the vicinity of Q$^{+}$ and R, respectively.

\subsubsection{Vicinity of Q$^{+}$}

As we leave the vicinity of Q, we begin the outside solution near $y = Y_{\rm Q} = c + 2/3$, which transforms Eq.~\eqref{eq:x_dot} as
\begin{equation}
\dot{x} \;=\; x \;-\; \frac{x^{3}}{3} \;-\; \frac{2}{3} \;=\; -\,\frac{1}{3}\;(x-1)^{2}\,(x + 2),
\end{equation}
which can be integrated to yield the inverse solution
\[-\,3\,(t - t_{a}) = \ln\left[\frac{(x+2)\,(x_{a} - 1)}{(x_{a} + 2)\,(x - 1)}\right] \;-\; \frac{3}{x - 1} \;+\;  \frac{3}{x_{a} - 1}, \]
where $t_{a}$ is an arbitrary integration constant. We now substitute $x = 1 - \xi$ to study the behavior in the vicinity of $1^{-}$, which results in a simple pole at $\xi = 0^{+}$ so that, ignoring the subdominant logarithmic singularity, we obtain
\begin{eqnarray}
\xi \;=\; \frac{1}{t - t_{1}} \;=\; \frac{1}{\varepsilon_{\rm Q}^{2/3}\,s} &\equiv& 1 \;-\; x \nonumber \\
 &=&  \varepsilon_{\rm Q}^{1/3}\;\frac{{\sf Ai}^{\prime}[\varepsilon_{\rm Q}\,(s_{1} - s)]}{{\sf Ai}[\varepsilon_{\rm Q}\,(s_{1} - s)]},
\end{eqnarray}
where we used
\begin{equation}
t_{1} \;\equiv\; t_{\rm Q}^{+} \;=\; t_{\rm Q}^{-} \;+\; \varepsilon_{\rm Q}^{2/3}\,s_{0}.
\label{eq:tQ_plus}
\end{equation}
In order to recover the same singularity in the inside solution \eqref{eq:x_Ai_Q}, we must have 
\begin{equation}
\lim_{s\rightarrow 0}\,{\sf Ai}[\varepsilon_{\rm Q}\,(s_{1} - s)] \;=\; {\sf Ai}(\varepsilon_{\rm Q}\,s_{1}) \;=\; 0,
\end{equation}
which yields the expression $\varepsilon_{\rm Q}\,s_{1} \equiv -\,\alpha = -\,2.3381...$, expressed in terms of the first root of ${\sf Ai}(x)$ for $x < 0$ \cite{NIST_Airy}. Hence, using $s_{0} = \alpha/\varepsilon_{\rm Q}$, we find the time \eqref{eq:tQ_plus} can be expressed as
\begin{equation}
 t_{\rm Q}^{+} \;=\;  t_{\rm Q}^{-} \;+\; \varepsilon_{\rm Q}^{-1/3}\,\alpha,
 \label{eq:tQp_epsilon}
 \end{equation}
 where $t_{\rm Q}^{-}$ is given by Eq.~\eqref{eq:tQ}, and
 \begin{equation}
X_{\rm R} = -\,2 - \varepsilon_{\rm Q}^{2/3}\,\alpha/3.
\label{eq:XR_alpha}
\end{equation}
This expression will be used in Eq.~\eqref{eq:tS_x}.
  
\subsubsection{Vicinity of R}

As we approach the vicinity of R, where $x \simeq -2$ and $y \simeq c + 2/3$, we introduce the boundary-layer representation
\begin{equation}
\left. \begin{array}{rcl}
x &=& -\,2 - \beta_{\rm Q}\,u \\
y &=& c + 2/3 + \beta_{\rm Q}^{2}\,v \\
t &=& t_{\rm Q}^{+} + \beta_{\rm Q}^{2}\,(s + s_{2})
\end{array} \right\},
\end{equation}
where $\beta_{\rm Q} = \varepsilon_{\rm Q}^{1/3}$ and $s_{2}$ is a constant of integration. Substituting this representation into Eq.~\eqref{eq:x_dot}, we find the approximate equation
\[ \frac{dx}{dt} \;=\; -\,\beta_{\rm Q}^{-1}\;\frac{du}{ds} \;\simeq\; 3\,\beta_{\rm Q}\,u, \]
which has the simple solution $u(s) = \exp[-3\,\varepsilon_{\rm Q}^{2/3}(s + s_{2})]$ and the solution
\begin{equation}
x(t) \;=\; -\,2 \;-\; \varepsilon_{\rm Q}^{1/3}\; \exp[-\,3\,(t - t_{\rm Q}^{+})].
\end{equation}
We now use the definition $x(t_{\rm R}) = X_{\rm R} = -\,2 \;-\; \varepsilon_{\rm Q}^{2/3}\;\alpha/3$, to obtain the expression $\varepsilon_{\rm Q}^{1/3}\,\alpha/3 = \exp[-3\,(t_{\rm R} - t_{\rm Q}^{+})]$, which yields the final result
\begin{equation}
t_{\rm R} \;\simeq\; t_{\rm Q}^{+} \;-\; \frac{1}{3}\;\ln\left(\varepsilon_{\rm Q}^{1/3}\right).
\label{eq:tR_log}
\end{equation}
Since this correction is subdominant in the limit $\epsilon \rightarrow 0$ when compared with $\epsilon^{2/3}$, i.e., $\epsilon^{1/3}\,\ln\left(\epsilon^{1/3}\right) \rightarrow 0$, we will ignore it in what follows and we conclude this Section with the time needed to go from the initial point P of the cycle PQRSP to its half point R to be given by  Eq.~\eqref{eq:tR_log} as
\begin{eqnarray}
t_{\rm R} &\simeq& t_{\rm Q}^{+} \;=\; t_{\rm Q}^{-} \;+\; \varepsilon_{\rm Q}^{-1/3}\,\alpha,
     \label{eq:tR_XP}
\end{eqnarray}
where $t_{\rm Q}^{-}$ is given by Eq.~\eqref{eq:tQ}, and an expression for $X_{\rm P}$ will be obtained in the next Section.

\section{\label{sec:RSP}Half-cycle RSP}

We now consider the second half-cycle \eqref{eq:RSP}, which begins at point $X_{\rm R} \equiv x(t_{\rm R})$, with $t_{\rm R}$ given by Eq.~\eqref{eq:tR_XP}.

\subsection{Segment R $\rightarrow$ S$^{-}$}

In the first segment R $\rightarrow$ S$^{-}$, we travel along the $x$-nullcline, which can be described by the derivative equation \eqref{eq:xcline_derivative}. Upon integration from $x = X_{\rm R}$ to an arbitrary point $X_{\rm R} < x < -1$, we obtain 
\begin{eqnarray}
 &&D_{c}\,\left(t(x) - t_{\rm R}\right) \;=\; A_{c}\,\ln\left(\frac{x - x_{c}}{X_{\rm R} - x_{c}}\right) \nonumber \\
  &&- B_{c}\,\ln\left(\frac{Z_{c}(x)}{Z_{c}(X_{\rm R})}\right) - C_{c}\,\Phi_{c}(x;X_{\rm R}). \label{eq:tS_x}
\end{eqnarray}
As we approach $x = -1^{-}$, we find the time taken to go from R to S$^{-}$ to be expressed as
\begin{eqnarray}
 &&D_{c}\,\left(t_{\rm S}^{-} - t_{\rm R}\right) \;=\; A_{c}\,\ln\left(\frac{1 + x_{c}}{x_{c} - X_{\rm R}}\right) \nonumber \\
  &&- B_{c}\,\ln\left(\frac{Z_{c}(-1)}{Z_{c}(X_{\rm R})}\right) -  C_{c}\,\Phi_{c}(-1;X_{\rm R}) \label{eq:tS_delta} \\
     &\simeq&  A_{c}\,\ln\left(\frac{1 + x_{c}}{2 + x_{c}}\right) - B_{c}\,\ln\left(\frac{Z_{c}(-1)}{Z_{c}(-2)}\right) - C_{c}\Phi_{c}(-1;-2) \nonumber \\
     &&+\; \left(\frac{\cos^{2}\theta\,(\ov{c}_{+} - c)}{3 - \cos^{2}\theta\,(\ov{c}_{+} - c)}\right)\,\frac{\alpha\;D_{c}}{\varepsilon_{\rm Q}^{1/3}},
     \label{eq:tS_varepsilon}
\end{eqnarray}
where the expansion of Eq.~\eqref{eq:tS_delta} up to first order in $\epsilon^{-1/3}\alpha$ yields Eq.~\eqref{eq:tS_varepsilon}. We note that the $\alpha$ correction vanishes at $c = \ov{c}_{+}$. However, since large-amplitude relaxation oscillations disappear before reaching $\ov{c}_{+}$ (i.e., a canard implosion occurs below $\oc{c}_{+}$), this correction remains finite.

We now explore how the solution \eqref{eq:tS_x} behaves as we approach $-\,1^{-}$. For this purpose, we use Eqs.~\eqref{eq:tS_x} and \eqref{eq:tS_varepsilon}, and we obtain
\begin{eqnarray}
 &&D_{c}\,\left(t(x) - t_{\rm S}^{-}\right) \;=\; A_{c}\,\ln\left(\frac{x_{c} - x}{1+ x_{c}}\right) \nonumber \\
  &&-\; B_{c}\,\ln\left(\frac{Z_{c}(x)}{Z_{c}(-1)}\right) - C_{c}\,\Phi_{c}(x;-1). \label{eq:tS_xi}
\end{eqnarray}
Next, by substituting $x = -\,1 - \xi$ (with $\xi \ll 1$) into Eq.~\eqref{eq:tS_xi}, and expanding up to second order in $\xi$, we find
\begin{equation}
D_{c}\,\left(t - t_{\rm S}^{-}\right) \;\simeq\; -\;\frac{(x_{c}^{2} + \tan^{2}\theta)\,\xi^{2}}{(c - \ov{c}_{-})},
\end{equation}
which yields
\begin{equation}
\xi^{2}(t) \;=\; \epsilon\,\cos^{2}\theta\,(c - \ov{c}_{-})\;\left(t_{\rm S}^{-} - t\right) \;\equiv\; \varepsilon_{\rm S}\;\left(t_{\rm S}^{-} - t\right).
\label{eq:varepsilon_S}
\end{equation}
Hence, as we approach $-\,1^{-}$, the {\it outside} solution $x(t)$ is approximates as
\begin{equation}
x(t) \;\simeq\; -\,1 \;-\; \sqrt{\varepsilon_{\rm S}\;\left(t_{\rm S}^{-} - t\right)}.
\label{eq:x_out_S}
\end{equation}
Here, we note that since $c > 1/6$, the square-root radicand is positive for $t < t_{\rm S}^{-}$.

\subsection{Segments S$^{-}$ $\rightarrow$ S$^{+}$}

The second segment follows a boundary-layer representation of the FHN solution in the vicinity of point S $(x = -1,\; Y_{\rm S} = c - 2/3)$. This situation is described as a boundary-layer problem, which is represented by the transformation
\begin{eqnarray}
    x &=& -\,1 \;-\; \beta_{\rm S}\;u, \label{eq:x_uS} \\
    y &=& Y_{\rm S} \;-\; \beta_{\rm S}^{2}\,v, \label{eq:y_vS} \\
    t &=& t_{\rm S}^{-} \;+\; \beta_{\rm S}^{2}\,(s + s_{4}), \label{eq:t_sS}
\end{eqnarray}
where $s_{4}$ is a constant of integration and $\beta_{\rm S}$ will be determined as follows.

By substituting this transformation into Eqs.~\eqref{eq:x_dot}-\eqref{eq:y_dot}, we obtain the approximate equations
\begin{eqnarray}
    \frac{du}{ds} &\simeq& -\;\beta_{\rm S}^{3}\,\left( u^{2} \;+\; v \right), \label{eq:u_sS} \\
    \frac{dv}{ds} &\simeq& \varepsilon_{\rm S}(c),
    \label{eq:varepsilon_S}
\end{eqnarray}
where $\varepsilon_{\rm S}$ is defined in Eq.~\eqref{eq:varepsilon_S}. We now define $\sigma \equiv \varepsilon_{\rm S}\,(s_{5} - s)$, so that $v = -\,\sigma$, and we use the Riccati transformation $u(s) \equiv -\,\psi^{\prime}(\sigma)/\psi(\sigma)$, to obtain
\begin{eqnarray}
    \frac{du}{ds} &=& \varepsilon_{\rm S}\;\frac{\psi^{\prime\prime}}{\psi} \;-\; \varepsilon_{\rm S}\;\left(\frac{\psi^{\prime}}{\psi}\right)^{2} \nonumber \\
     &=& \varepsilon_{\rm S}\;
    \frac{\psi^{\prime\prime}}{\psi} \;-\; \varepsilon_{\rm S}\;u^{2} \;=\; -\;\beta_{\rm S}^{3}\,u^{2} \;+\; \beta_{\rm S}^{3}\;\sigma,
    \label{eq:u_sigma_S}
\end{eqnarray}
which yields the identity
\begin{equation}
    \beta_{\rm S} \;\equiv\; \varepsilon_{\rm S}^{1/3},
\end{equation}
so that Eq.~\eqref{eq:u_sigma} yields the Airy equation \cite{NIST_Airy} $\psi^{\prime\prime} = \sigma\;\psi$, whose regular solution is $\psi(\sigma) = {\sf Ai}(\sigma)$. 

The solution \eqref{eq:x_uS} is, therefore, expressed as
\begin{equation}
    x \;=\; -\,1 \;+\; \beta_{\rm S}\;\frac{{\sf Ai}^{\prime}(\sigma)}{{\sf Ai}(\sigma)},
    \label{eq:x_Ai_S}
\end{equation}
which yields, using ${\sf Ai}^{\prime}(\sigma)/{\sf Ai}(\sigma) \simeq -\,\sqrt{\sigma}$ in the limit $0 < \sigma \ll 1$ \cite{NIST_Airy}, the approximate {\it inside} solution
\begin{equation}
    x \;\simeq\; -\,1 \;-\; \beta_{\rm S}\;\sqrt{\sigma} \;=\; -\,1 \;-\; \sqrt{\varepsilon_{\rm S}\,\beta_{\rm S}^{2}(s_{5} - s)}.
\end{equation}
This inside solution can be matched to the outside solution \eqref{eq:x_out_S}, now expressed as
\begin{equation}
    x \;=\; -\,1 \;-\; \sqrt{\varepsilon_{\rm S}\;(t_{\rm S}^{-} - t)} \;=\; -\,1 \;-\; \sqrt{\varepsilon_{\rm S}\;\beta_{\rm S}^{2}(-s_{4} - s)},
\end{equation}
which yields the matching condition $s_{5} = -\,s_{4}$.

Finally, when the variable $x$ is near $-1$, the variable $y$ is near $Y_{\rm S}$, so that Eq.~\eqref{eq:y_vS} becomes
\begin{equation}
    y \;=\; Y_{\rm S} \;-\; \varepsilon_{\rm S}^{5/3}\;(s - s_{5}) \;=\; c \;-\; 2/3 \;-\; \varepsilon_{\rm S}^{5/3}\;(s + s_{4}), 
\end{equation}
which can be used to approximate $Y_{\rm P}$ as
\begin{equation}
    Y_{\rm P} \;=\; Y_{\rm P} \;-\; \delta y^{+} \;\simeq\; c \;-\; 2/3 \;-\; \varepsilon_{\rm S}^{5/3}\;s_{4},
\end{equation}
so that
\begin{equation}
    \delta y^{+} \;\equiv\; \varepsilon_{\rm S}^{5/3}\;s_{4} \;\simeq\; 3\;\delta x^{+},
\end{equation}
and, therefore, the position $X_{\rm P}$ is approximately given as
\begin{equation}
    X_{\rm P} \;\equiv\; 2 \;+\; \delta x^{+} \;=\; 2 \;+\; \varepsilon_{\rm S}^{5/3}\;s_{4}/3.
    \label{eq:XR_s0}
\end{equation}

\subsection{Segment S$^{+}$ $\rightarrow$ P}

\subsubsection{Vicinity of S$^{+}$}

As we leave the vicinity of S, we begin the outside solution near $y = Y_{\rm S} = c - 2/3$, which transforms Eq.~\eqref{eq:x_dot} as
\begin{equation}
\dot{x} \;=\; x \;-\; \frac{x^{3}}{3} \;+\; \frac{2}{3} \;=\; -\,\frac{1}{3}\;(x+1)^{2}\,(x - 2),
\end{equation}
which can be integrated to yield the inverse solution
\[
-\,3\,(t - t_{b}) \;=\; \ln\left[\frac{(x-2)\,(x_{b} + 1)}{(x_{b} - 2)\,(x + 1)}\right] \;-\; \frac{3}{x + 1} \;+\;  \frac{3}{x_{b} + 1}, \]
where $t_{b}$ is an arbitrary integration constant. We now substitute $x = -1 - \xi$ to study the behavior in the vicinity of $-1^{-}$, which results in a simple pole at $\xi = 0^{+}$ so that, ignoring the subdominant logarithmic singularity, we obtain
\begin{eqnarray}
\xi \;=\; \frac{1}{t - t_{2}} \;=\; \frac{1}{\varepsilon_{\rm S}^{2/3}\,s} &\equiv& -\,1 \;-\; x \nonumber \\
 &=& -\,\varepsilon_{\rm S}^{1/3}\;\frac{{\sf Ai}^{\prime}[\varepsilon_{\rm S}\,(s_{5} - s)]}{{\sf Ai}[\varepsilon_{\rm S}\,(s_{5} - s)]}
\end{eqnarray}
where we used
\begin{equation}
t_{2} \;\equiv\; t_{\rm S}^{+} \;=\; t_{\rm S}^{-} \;+\; \varepsilon_{\rm S}^{2/3}\,s_{4}.
\label{eq:tS_plus}
\end{equation}
In order to recover the same singularity in the inside solution \eqref{eq:x_Ai_S}, we must have 
\begin{equation}
\lim_{s\rightarrow 0}\,{\sf Ai}[\varepsilon_{\rm S}\,(s_{5} - s)] \;=\; {\sf Ai}(\varepsilon_{\rm S}\,s_{5}) \;=\; 0,
\end{equation}
which yields the expression $\varepsilon_{\rm S}\,s_{5} \equiv -\,\alpha = -\,2.3381...$, expressed in terms of the first root of ${\sf Ai}(x)$ for $x < 0$ \cite{NIST_Airy}. Hence, using $s_{4} = \alpha/\varepsilon_{\rm S}$, we find the time \eqref{eq:tS_plus} can be expressed as
\begin{equation}
 t_{\rm S}^{+} \;=\;  t_{\rm S}^{-} \;+\; \varepsilon_{\rm S}^{-1/3}\,\alpha,
 \label{eq:tSp_epsilon}
 \end{equation}
 where $t_{\rm S}^{-}$ is given by Eq.~\eqref{eq:tS_varepsilon}, and
 \begin{equation}
X_{\rm P} \;=\; 2 \;+\; \varepsilon_{\rm S}^{2/3}\,\alpha/3.
\label{eq:XP_alpha}
\end{equation}
When we substitute this expression into Eq.~\eqref{eq:tR_XP} and expand up to first order in $\epsilon^{-1/3}\alpha$, we obtain
\begin{eqnarray}
t_{\rm R} &\simeq& \frac{A_{c}}{D_{c}}\,\ln\left(\frac{1 - x_{c}}{2 - x_{c}}\right) - \frac{B_{c}}{D_{c}}\,\ln\left(\frac{Z_{c}(1)}{Z_{c}(2)}\right)  - \frac{C_{c}}{D_{c}}\;\Phi_{c}(1;2) \nonumber \\
 &&+\;\left(\frac{\cos^{2}\theta\,(c - \ov{c}_{-})}{3 - \cos^{2}\theta\,(c - \ov{c}_{-})}\right)\,\frac{\alpha}{\varepsilon_{\rm S}^{1/3}} \;+\; \frac{\alpha}{\varepsilon_{\rm Q}^{1/3}}.
     \label{eq:tR_alpha}
\end{eqnarray}
We note that the first $\alpha$ correction vanishes at $\ov{c}_{-}$. However, since large-amplitude relaxation oscillations appear after $\ov{c}_{-}$ (i.e., a canard explosion occurs above $\ov{c}_{-}$), this correction remains finite.
  
\subsubsection{Vicinity of P}

As we approach the vicinity of P, where $x \simeq 2$ and $y \simeq c - 2/3$, we introduce the boundary-layer representation
\begin{equation}
\left. \begin{array}{rcl}
x &=& 2 + \beta_{\rm S}\,u \\
y &=& c - 2/3 + \beta_{\rm S}^{2}\,v \\
t &=& t_{\rm S}^{+} + \beta_{\rm S}^{2}\,(s + s_{6})
\end{array} \right\},
\end{equation}
where $\beta_{\rm S} = \varepsilon_{\rm S}^{1/3}$ and $s_{6}$ is a constant of integration. Substituting this representation into Eq.~\eqref{eq:x_dot}, we find the approximate equation
\[ \frac{dx}{dt} \;=\; \beta_{\rm S}^{-1}\;\frac{du}{ds} \;\simeq\; -\,3\,\beta_{\rm S}\,u, \]
which has the simple solution $u(s) = \exp[-3\,\varepsilon_{\rm S}^{2/3}(s + s_{6})]$ and the solution
\begin{equation}
x(t) \;=\; 2 \;+\; \varepsilon_{\rm S}^{1/3}\; \exp[-\,3\,(t - t_{\rm S}^{+})].
\end{equation}
We now use the definition $x(t_{\rm P}) = X_{\rm P} = 2 \;+\; \varepsilon_{\rm S}^{2/3}\;\alpha/3$, to obtain the expression $\varepsilon_{\rm S}^{1/3}\,\alpha/3 = \exp[-3\,(t_{\rm P} - t_{\rm S}^{+})]$, which yields the final result
\begin{equation}
t_{\rm P} \;\simeq\; t_{\rm S}^{+} \;-\; \frac{1}{3}\;\ln\left(\varepsilon_{\rm S}^{1/3}\right).
\label{eq:tP_log}
\end{equation}
Since this correction is subdominant in the limit $\epsilon \rightarrow 0$ when compared with $\epsilon^{2/3}$, i.e., $\epsilon^{1/3}\,\ln\left(\epsilon^{1/3}\right) \rightarrow 0$, we will ignore it in what follows and we conclude this Section with the time needed to go from the point R of the half-cycle RSP to the final point P to be given as
\begin{eqnarray}
t_{\rm P} &\simeq& t_{\rm S}^{+} \;=\; t_{\rm S}^{-} \;+\; \varepsilon_{\rm S}^{-1/3}\,\alpha.
\end{eqnarray}

\section{Asymptotic Expression for the FHN Period}

\begin{figure}
\epsfysize=2in
\epsfbox{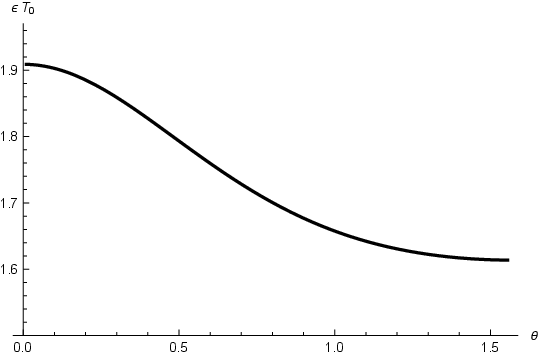}
\caption{Plot of $\epsilon\,T_{0}(0,\theta)$, defined in Eq.~\eqref{eq:tFHN_min}, as a function of $\theta$. For the numerical auxiliary parameters \eqref{eq:numerical}, we find $\epsilon\,T_{0}(0,\theta_{0}) = 1.805$.}
\label{fig:T0_theta}
\end{figure}

We now combine Eqs.~\eqref{eq:tS_varepsilon}, \eqref{eq:tSp_epsilon}, and \eqref{eq:tR_alpha} to obtain
\begin{equation}
T_{\alpha}(x_{c},\theta) \equiv\; T_{0}(x_{c},\theta) + \frac{\alpha\Psi_{c}(\theta)}{\epsilon^{1/3}},
 \label{eq:tFHN}
\end{equation}
where, using the decomposition \eqref{eq:p_123}, the first term can be explicitly expressed as
\begin{eqnarray}
T_{0}(x_{c},\theta) &\equiv&-\,\frac{3}{\epsilon}\,\sec^{2}\theta\sum_{k=1}^{3} p_{k}\ln\left(\frac{4 - x_{k}^{2}}{1 - x_{k}^{2}}\right) \label{eq:tfhn_0} \\
 &=& \frac{A_{c}}{D_{c}}\;\ln\left(\frac{1 - x_{c}^{2}}{4 - x_{c}^{2}}\right) \nonumber \\
  &&\;- \frac{B_{c}}{D_{c}} \ln\left(\frac{(x_{c}^{2} + 1 + 3\,\tan^{2}\theta)^{2} - x_{c}^{2}}{(x_{c}^{2} + 4 + 3\,\tan^{2}\theta)^{2} - 4\,x_{c}^{2}}\right) \nonumber \\
  &&-\; \frac{C_{c}}{D_{c}}\;\left[  \Phi_{c}(1;2) + \Phi_{c}(-1;-2)\right], \nonumber
\end{eqnarray}
which has a minimum value at $x_{c}(\ov{c}) = 0$:
\begin{eqnarray}
T_{0}(0,\theta)  &=& \frac{(1 + 3\,\tan^{2}\theta)}{\epsilon\,\sin^{2}\theta} \ln\left(\frac{4 + 3\,\tan^{2}\theta}{1 + 3\,\tan^{2}\theta}\right) \nonumber \\
 &&-\; \frac{\ln 4}{\epsilon\,\sin^{2}\theta},
\label{eq:tFHN_min}
\end{eqnarray}
where $\epsilon\,T_{0}(0,\theta)$ is shown in Fig.~\ref{fig:T0_theta}, which ranges from $1.91$ at $\theta = 0$ and $1.61$ at $\theta = \pi/2$. For $\epsilon = 10^{-3}$ and $\theta_{0} = \arccos(2/\sqrt{5})$, we find $T_{0}(0,\theta_{0}) = 1805$.

\subsection{First-order correction}

\begin{figure}
\epsfysize=2in
\epsfbox{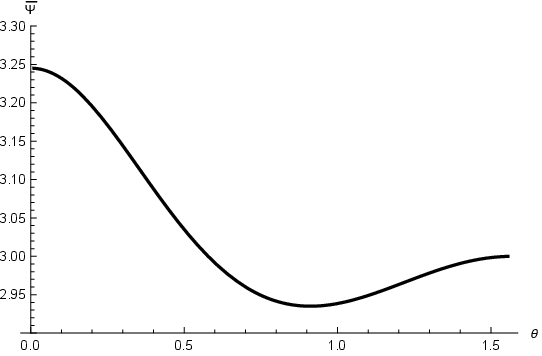}
\caption{Plot of $\ov{\Psi}(\theta)$, defined in Eq.~\eqref{eq:Psi_min} as a function of $\theta$. For the numerical auxiliary parameters \eqref{eq:numerical}, we find $\ov{\Psi}(\theta_{0}) = 3.053$.}
\label{fig:Psi0_theta}
\end{figure}

\begin{figure}
\epsfysize=2in
\epsfbox{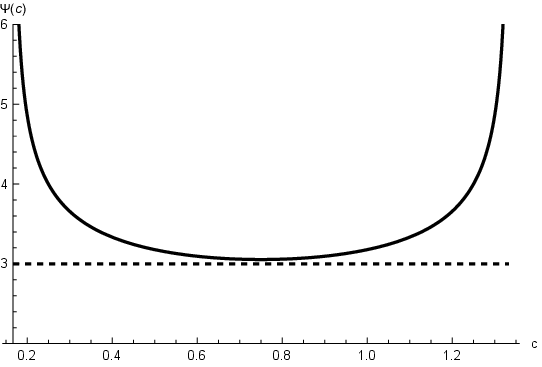}
\caption{Plot of $\Psi_{c}(\theta_{0})$ as a function of $c$, using the numerical auxiliary parameters \eqref{eq:numerical}, which is an even function of $(c - 3/4)$ with a minimum near 3.}
\label{fig:Psi_c}
\end{figure}

The function
\begin{eqnarray}
\Psi_{c}(\theta) &\equiv& \left(\frac{\epsilon}{\varepsilon_{\rm Q}(c)}\right)^{1/3} \left[ 1 \;+\; \left(\frac{\cos^{2}\theta\,(\ov{c}_{+} - c)}{3 - \cos^{2}\theta\,(\ov{c}_{+} - c)}\right) \right] \nonumber \\
 &&+\; \left(\frac{\epsilon}{\varepsilon_{\rm S}(c)}\right)^{1/3} \left[ 1 \;+\; \left(\frac{\cos^{2}\theta\,(c - \ov{c}_{-})}{3 - \cos^{2}\theta\,(c - \ov{c}_{-})}\right) \right] \nonumber \\
  &=& \frac{3\,[\epsilon/\varepsilon_{\rm Q}(c)]^{1/3}}{3 - \cos^{2}\theta\,(\ov{c}_{+} - c)} + \frac{3\,[\epsilon/\varepsilon_{\rm S}(c)]^{1/3}}{3 - \cos^{2}\theta\,(c - \ov{c}_{-})}, 
\label{eq:Psi_c}
\end{eqnarray}
is defined in terms of $\varepsilon_{\rm Q}(c)$ and $\varepsilon_{\rm S}(c)$, which are defined in Eqs.~\eqref{eq:varepsilon_Q} and \eqref{eq:varepsilon_S}, respectively. Here, we note that the function \eqref{eq:Psi_c}, which is shown in Fig.~\ref{fig:Psi_c} for the numerical auxiliary parameters \eqref{eq:numerical}, is an even function of $(c - \ov{c})$, with a minimum at $c = \ov{c}$:
\begin{equation}
\ov{\Psi}(\theta) \;\equiv\; \Psi_{\ov{c}}(\theta) \;=\;  \frac{18 \times 3^{1/3}}{(2 - \cos 2\theta)^{1/3}\,(7 + \cos 2\theta)},
\label{eq:Psi_min}
\end{equation}
which is shown in Fig.~\ref{fig:Psi0_theta}. Here, for $\theta_{0} = \arccos(2/\sqrt{5})$, we find $\ov{\Psi}(\theta_{0}) = (15/7)^{1/3}\,45/19 \simeq 3.05$.

The fact that, according to Fig.~\ref{fig:Psi0_theta}, $\Psi_{c}(\theta)$ has a minimum in the neighborhood of $3$, we are able to introduce a useful approximation for the FHN period
\begin{equation}
T_{\alpha}^{\rm D}(x_{c},\theta) \;\equiv\; T_{0}(x_{c},\theta) \;+\; 3\,\alpha\;\epsilon^{-1/3}, 
\label{eq:TFHN_D}
\end{equation}
where the correction is identical to the correction obtained for the unbiased van der Pol period by Dorodnitsyn \cite{Dorodnitsyn_1953}.

\begin{figure}
\epsfysize=2in
\epsfbox{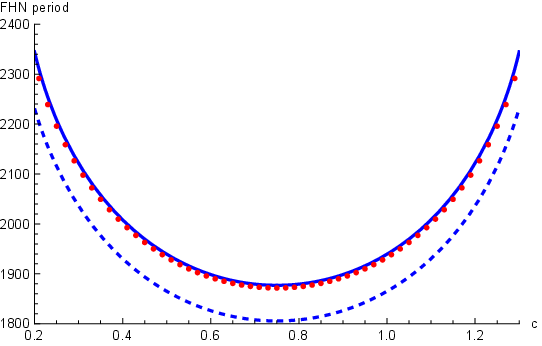}
\caption{Plots of the FHN period  $T_{\alpha}(x_{c},\theta_{0})$, defined in \eqref{eq:tFHN}, as a function of $c$ (shown as a solid blue curve) using the numerical auxiliary parameters \eqref{eq:numerical}, with the numerical values for the FHN period shown as red dots. In addition, the uncorrected FHN period $T_{0}(x_{c},\theta_{0})$, defined in Eq.~\eqref{eq:tfhn_0}, is shown as a dashed blue curve.}
\label{fig:FHN_period}
\end{figure}

\subsection{Numerical accuracy of the FHN period}

\begin{figure}
\epsfysize=2in
\epsfbox{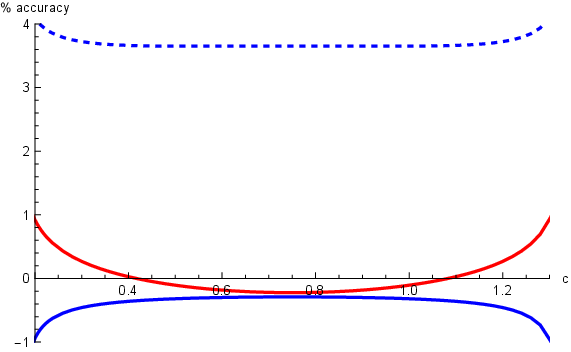}
\caption{Plots of the percent accuracy $(T_{\rm num}/T_{\rm theory} - 1)\times 100\%$ for the corrected FHN period $T_{\alpha}(x_{c},\theta_{0})$ (solid blue curve) and the uncorrected FHN period $T_{0}(x_{c},\theta_{0})$ as functions of $c$, using the numerical auxiliary parameters \eqref{eq:numerical}. Also shown is the approximate FHN period $T_{\alpha}^{\rm D}(x_{c},\theta_{0})$ (solid red curve).}
\label{fig:FHN_accuracy}
\end{figure}

\begin{figure}
\epsfysize=2in
\epsfbox{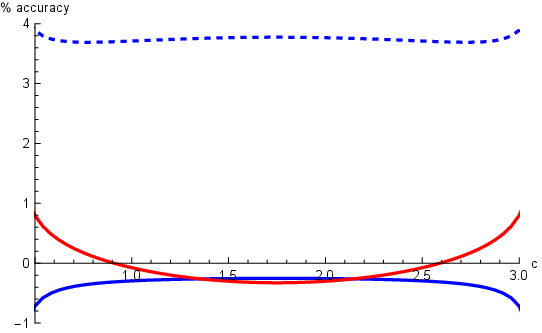}
\caption{Plots of the percent accuracy $(T_{\rm num}/T_{\rm theory} - 1)\times 100\%$ for the corrected FHN period $T_{\alpha}(x_{c},\theta_{0})$ (solid blue curve) and the uncorrected FHN period $T_{0}(x_{c},\theta_{0})$ as functions of $c$, using the new auxiliary parameters auxiliary parameters $(a,b,\ov{c}) = (7/8,1/2,7/4)$ and $\theta_{1} = \arccos(1/\sqrt{2}) = \pi/4$. Also shown is the approximate FHN period $T_{\alpha}^{\rm D}(x_{c},\theta_{0})$ (solid red curve).}
\label{fig:FHN_accuracy_2}
\end{figure}

Figure \ref{fig:FHN_period} shows a plot of the FHN period \eqref{eq:tFHN} (shown as a solid blue curve) as a function of $c$, with the numerical values for the FHN period shown as red dots. Here, we note that, while the analytical formula \eqref{eq:tFHN} slightly overestimates the numerical values for the FHN period, the uncorrected period \eqref{eq:tfhn_0} (shown as a dashed blue curve) clearly underestimates the numerical values. 

A useful measure of the accuracy of the asymptotic FHN period \eqref{eq:tFHN}, compared with the numerical results, is shown in Fig.~\ref{fig:FHN_accuracy}. Here, we see that the uncorrected FHN period \eqref{eq:tfhn_0}  (shown as a dashed blue curve) is about $4\%$ below the numerical FHN period, while the corrected FHN period \eqref{eq:tFHN} (shown as a solid blue curve) is about $0.3\,\%$ above the numerical FHN period. 

Surprisingly, the Dorodnitsyn-corrected FHN period \eqref{eq:TFHN_D} (shown as a solid black curve) is as good or better than the corrected FHN period \eqref{eq:tFHN}. Hence, it might quite convenient to use the approximation \eqref{eq:TFHN_D} for the FHN period in the asymptotic limit $\epsilon \ll 1$. This same correction was also seen as a good approximation of the period for the biased van der Pol relaxation oscillations reported elsewhere \cite{Brizard_Carrico}.

Finally, if we change the auxiliary parameters to $(a,b,\ov{c}) = (7/8,1/2,7/4)$ and $\theta_{1} = \arccos(1/\sqrt{2}) = \pi/4$, with $\ov{\Psi}(\theta_{1}) \simeq 2.94$, the plots of $T_{\alpha}(x_{c},\theta_{1})$ and $T_{0}(x_{c},\theta_{1})$ remain qualitatively the same as the plots shown in Fig.~\ref{fig:FHN_period}, with new minima $T_{0}(0,\theta_{1}) \simeq 1704$ and $T_{\alpha}(0,\theta_{1}) \simeq 1773$ at $c = 7/4$. Once again, Fig.~\ref{fig:FHN_accuracy_2} shows that the percent accuracy of the theoretical FHN periods remain quantitatively the same as those found in Fig.~\ref{fig:FHN_accuracy}.

\section{Summary}

In the present work, we have adopted an abridged asymptotic analysis, derived from the asymptotic analysis carried out by Dorodnitsyn \cite{Dorodnitsyn_1953} for the unbiased van der Pol equations, to obtain a general asymptotic expression for the period of the FitzHugh-Nagumo (FHN) equations \eqref{eq:x_dot}-\eqref{eq:y_dot}, which are parametrized by the control parameter $c$ and the auxiliary parameters $(a,b) \equiv (\ov{c}\cos^{2}\theta,\,\cos^{2}\theta)$. 

Here, the FHN period \eqref{eq:tFHN} is expressed as a sum of the lowest-order term $T_{0}(x_{c},\theta)$, which is defined in Eq.~\eqref{eq:tfhn_0} with the single fixed-point root $x_{c}(\ov{c},\theta)$ defined in Eq.~\eqref{eq:x2_c}, and the first-order correction $\alpha\,\Psi_{c}(\theta)/\epsilon^{1/3}$, where the function $\Psi_{c}(\theta)$ is defined in Eq.~\eqref{eq:Psi_c}. We note that the lowest-order period \eqref{eq:tfhn_0}, which was previously derived \cite{Brizard_2021} for the numerical auxiliary parameters \eqref{eq:numerical}, is now expressed as a general function of the FHN parameters $(x_{c},\theta)$. While the accuracy of the lowest-order period \eqref{eq:tfhn_0} was about $4\%$ of the numerical FHN period (see Figs.~\ref{fig:FHN_accuracy}-\ref{fig:FHN_accuracy_2}), the corrected FHN period \eqref{eq:tFHN} is shown to be accurate to within $1\%$ of the numerical FHN period for the general auxiliary parameters. In addition, the Dorodnitsyn correction \eqref{eq:TFHN_D} is shown to be a suitable approximation for the FHN period, as was observed in our previous (unpublished) work \cite{Brizard_2021}.

Future work might consider applications of the same abridged asymptotic analysis for the relaxation oscillations found in oscillating chemical reactions \cite{Brizard_Berry}.

\acknowledgements

The Authors wish to acknowledge financial support from the 2026 Saint Michael's College Trustee Scholar Academic Year research fellowship.

\end{document}